\documentclass{aa}  

\usepackage{graphicx}
\usepackage{txfonts}
\usepackage{lipsum}
\usepackage{hyperref}
\usepackage{subcaption}    
\usepackage{cuted}
\usepackage{stfloats}
\usepackage{lscape}             % to rotate a single page table, example in appendix.
\usepackage{placeins}           % useful with \FloatBarrier, to keep 
\usepackage[usenames]{color}
\usepackage{xcolor, colortbl}

\newcommand{\hMpc}{\,h^{-1}\,\mathrm{Mpc}}
\newcommand{\Msun}{\,h^{-1}\,\mathrm{M}_\odot} 

\newcommand{\bvec}[1]{\mathbf{#1}}

\begin{document}

%%%%%%%%%%%%%%%%%%%%%%%%%%%%%%%%%%%%%%%%
% if you use custom commands in your title,
% ensure to check your title when submitting!
%%%%%%%%%%%%%%%%%%%%%%%%%%%%%%%%%%%%%%%%
   \title{A multipolar expansion of halo-by-halo bias to probe large-scale anisotropies}

   %\subtitle{Subtitle}

%%%%%%%%%%%%%%%%%%%%%%%%%%%%%%%%%%%%%%%%
% Please separate each author with the \and command
%
% Please do not include ORCIDs next to author names.
% Only ORCIDs authenticated by individual authors in EDPS
% editorial system will be taken into account.
% ORCIDs included here will be removed.
%%%%%%%%%%%%%%%%%%%%%%%%%%%%%%%%%%%%%%%%

  \author{Constanza A. Soto-Suárez\inst{1}\fnmsep\inst{2}\fnmsep\thanks{Corresponding author: constanza.sotos@usm.cl}
        \and Antonio D. Montero-Dorta\inst{3}
        \and Aseem Paranjape\inst{4}
        \and Ravi K. Sheth\inst{5}
        \and Ignacio G. Alfaro\inst{3}
        \and Andrés Balaguera-Antolínez\inst{6}
        }

   \authorrunning{C. A. Soto-Suárez et al.}
   
   \institute{Departamento de Física, Universidad Técnica Federico Santa María, Casilla 110-V, Avda. España 1680, Valparaíso, Chile 
   \and Instituto de Física, Pontificia Universidad Católica de Valparaíso, Casilla 4950, Valparaíso, Chile
   \and Departamento de Física, Universidad Técnica Federico Santa María, Avenida Vicuña Mackenna 3939, San Joaquín, Santiago, Chile
   \and Inter-University Centre for Astronomy and Astrophysics, Ganeshkhind, Post Bag 4, Pune 411007, India
   \and Center for Particle Cosmology, University of Pennsylvania, Philadelphia, PA 19104, USA
   \and Independent Researcher, 38208, Santa Cruz de Tenerife, Spain
   }

   \date{Received --}

% \abstract{}{}{}{}{}
% 5 {} token are mandatory
 
  \abstract
   {The individual bias estimator assigns an isotropic bias to each tracer, without accounting for the anisotropy of the surrounding matter distribution. However, halos are not spherical, and their orientations are correlated with the large-scale tidal field, giving rise to intrinsic alignments.}
   {We introduce a new estimator, the multipolar bias, which generalizes the isotropic individual bias estimator to include directional information, and present several proof-of-concept applications.}
   {We weight the Fourier-space cross-correlation between each tracer and the dark matter density field by spherical harmonics defined in the frame of the tracer, with the polar axis aligned with its major axis. The monopole of the resulting multipole biases, $b_{0,0}$, is the isotropic individual bias, while the higher multipoles $b_{\ell,m}$ quantify the anisotropy of the surrounding matter. We validate the estimator on analytic Gaussian profiles, showing that the quadrupole $b_{2,0}$ is negative for prolate but positive for oblate profiles.}
   {For central galaxies in the $z=0$ outputs of the TNG300 magnetohydrodynamical simulation, the mean dipole $b_{1,0}$ is consistent with zero, as expected from the arbitrary sign of the halo axis. The quadrupole, $b_{2,0}$, is negative in all environments: the matter around halos is, on average, elongated along their major axis. Its amplitude grows with halo mass, from $\approx-0.1$ at $M_{200}\simeq10^{11}\,h^{-1}\mathrm{M}_\odot$ to $\approx-1.2$ at $\simeq10^{14.2}\,h^{-1}\mathrm{M}_\odot$, and is largest in nodes and filaments. Unlike the monopole, the mean quadrupole of filament galaxies shows no clear dependence on filament length. The dependence on galaxy color is weak. Individual values of $b_{2,0}$ are broadly distributed, so the mean signal reflects a small asymmetry.}
   {The multipolar bias provides an object-by-object measure of the large-scale anisotropy around tracers. It is linear in the matter density field and sensitive to the tidal environment. Observational analogs can be built from galaxy shapes and the galaxy density field.}


   \maketitle
   \nolinenumbers

\section{Introduction}
\label{sec:intro}

Galaxies populate dark matter halos. Generically, these halos are not spherical, and the protohalo patches from which they assembled their mass were not spherical either. As a result, they did not form from a purely spherical collapse that is determined by the enclosed density; the asphericity of the tidal field also matters \citep{bm1996, Sheth2001, Hahn2009, Borzyszkowski2017}. The effect is such that halo abundances are suppressed in regions where the large-scale tidal field is enhanced, and is most clearly seen for the most massive halos \citep{Sheth2013, xcorrs2017}. However, the effect on abundances is small compared to the dependence on density. This is primarily because density is a first-order quantity in perturbation theory, whereas the tidal shear is second order. Indeed, tidal shear is one of the second-order rotational invariants that are commonly included in effective field theory descriptions of large-scale structure \citep{chan2012,desjacques2013,bias2018}. Despite being second order, the tidal shear field has been shown to play a significant role in the galaxy clustering signal: galaxies in regions where the shear is large cluster differently \citep{ParanjapeSDSS2018, Alam2019, Alam2024}.

In the present study, our goal is to highlight another measurement that is sensitive to the tidal shear -- one that is not obviously higher order. This other approach is motivated by the fact that the halo--matter cross-correlation shows an enhanced clustering signal along the major axis of halos in N-body simulations \citep{Faltenbacher2012}, an effect whose observational counterpart has been detected along the major axis of massive galaxies \citep{Li2013}. This is closely related to the fact that clusters have long been known to point toward one another \citep{Binggeli1982}, i.e., they show intrinsic alignments \citep[for a review, see][]{IAguide2024}. These intrinsic alignments can be understood as arising from the tidal shear field \citep{Papai2013, Okumura2019, Okumura2025}.

The correlation between halo properties and the larger-scale environment generally goes by the name of `bias'. This bias is usually quantified using pair (or higher-order) correlations. However, if one accepts that objects may have a range of larger-scale environments, then these correlations correspond to specific moments of the distribution of environments. This view of bias was demonstrated by \citet{mps2012} and \citet{xcorrs2017}, where pair correlations were written as explicit weighted sums over the environments of individual tracers. In real space, the halo-by-halo density or shear bias weights are given by orthogonal polynomials of the density or shear fields. \citet{paranjape2018} showed how to write the lowest-order density bias term as a sum over Fourier modes. This individual bias has since been used to show that the tidal anisotropy of the cosmic web is the primary indicator of halo assembly bias \citep{Ramakrishnan2019}, to study secondary halo bias and its connection with the cosmic web through cosmic time \citep{BalagueraAntolinez2024a, BalagueraAntolinez2024b}, and to evaluate the bias of galaxies in filaments and around cosmic voids \citep{MonteroDorta2025a, SotoSuarez2026, Alfaro2026}, as well as in modified gravity \citep{GarciaFarieta2025}. Of course, that approach can be extended to higher-order density bias, but doing so is not our focus here. It is also straightforward to extend it to estimate tidal shear bias from the Fourier modes, but this is not our focus either. Rather, our goal is to generalize \citet{paranjape2018} to the intrinsic-alignment type of signal, that is, to turn what was an isotropic estimator into an anisotropic one.

This paper is organized as follows. In Sect.~\ref{sec:method}, we generalize the individual bias estimator to a set of multipole biases defined in the frame of each halo, and explain what these quantities measure. Section~\ref{sec:sims} applies the estimator to halos and galaxies identified in a cosmological simulation. Section~\ref{sec:data} describes the TNG300 simulation, the halo and galaxy samples drawn from it, and the cosmic web classifications used in the analysis. Section~\ref{sec:halos} presents a qualitative discussion based on the halo distribution, while Sect.~\ref{sec:results} provides a more quantitative analysis of the multipole biases of TNG300 central galaxies as a function of halo mass, cosmic web environment, galaxy color, and filament length. We discuss the interpretation and applications of our results in Sect.~\ref{sec:disc} and summarize our conclusions in Sect.~\ref{sec:conclusions}. Appendix~\ref{app:test} validates the estimator on analytic density profiles.

%-----------------------------------------

\section{The multipolar bias estimator}
\label{sec:method}
 
\subsection{From the individual bias to its multipoles}
\label{sec:derivation}

We generalize the object-by-object bias estimator
\citep{paranjape2018} to retain directional information
through the multipole coefficients $A_{\ell m}$ and
the corresponding multipole biases $b_{\ell,m}$.
 
Consider $N_{\rm t}$ tracers at positions $\bvec{x}_t$ in a cubic, periodic box of volume $V$, and let $\delta(\bvec{x})$ be the dark matter density contrast, with Fourier transform $\delta(\bvec{k})$. For $\bvec{k}\neq0$, the Fourier transform of the tracer density contrast is

\begin{equation}
  \delta_{\rm t}(\bvec{k}) = \frac{1}{N_{\rm t}}\sum_{t}
  e^{-i\bvec{k}\cdot\bvec{x}_t}.
  \label{eq:deltat}
\end{equation}

The tracer--matter cross-power spectrum is $P_{\rm tm}(k)=\langle\delta_{\rm t}(\bvec{k})\,\delta^{\ast}(\bvec{k})\rangle_k$, where $\langle\cdot\rangle_k$ denotes an average over the modes in a spherical shell of radius $k=|\bvec{k}|$. On large scales $P_{\rm tm}=b\,P_{\rm mm}$, with $P_{\rm mm}$ the matter power spectrum, so that, using Eq.~(\ref{eq:deltat}), the linear bias of the population is the mean of individual contributions, $b=N_{\rm t}^{-1}\sum_t b_t$, with

\begin{equation}
  b_t = \left\langle \frac{\langle e^{-i\bvec{k}\cdot\bvec{x}_t}\,
        \delta^{\ast}(\bvec{k})\rangle_k}{P_{\rm mm}(k)}\right\rangle_{\text{low-}k},
  \label{eq:bi}
\end{equation}
where the outer average is over low-$k$ modes \citep{paranjape2018,ParanjapeAlam2020}. 
 
The shell average (inner angle brackets) in Eq.~(\ref{eq:bi}) marginalizes over the angular dependence of the wave vector $\bvec{k}$. To include this information, we weight the same quantity by spherical harmonics $Y_{\ell m}(\hat{\bvec{k}})$. We define the density-weighted multipole of a Fourier-space field $f(\bvec{k})$ as

\begin{equation}
  A_{\ell m}\left[f(\bvec{k}),k\right]
  = \sqrt{4\pi}\,\left\langle f(\bvec{k})\,\delta^{\ast}(\bvec{k})\,
    Y_{\ell m}(\hat{\bvec{k}})\right\rangle_k ,
  \label{eq:Alm_def}
\end{equation}
where $\hat{\bvec{k}}=\bvec{k}/k$. Since $\sqrt{4\pi}\,Y_{00}=1$, the monopole $A_{00}[f(\bvec{k})=e^{-i\bvec{k}\cdot\bvec{x}_t},k]$ is exactly the numerator of Eq.~(\ref{eq:bi}), and $A_{00}[\delta,k]$ is the matter power spectrum. The multipole biases are the natural generalization of the individual bias,

\begin{equation}
  b_{\ell,m}(\bvec{x}_t)=\left\langle
  \frac{A_{\ell m}\left[e^{-i\bvec{k}\cdot\bvec{x}_t},k\right]}
       {P_{\rm mm}(k)}\right\rangle_{\text{low-}k},
  \label{eq:blm_def}
\end{equation}
so that $b_{0,0}=b_t$.
 
\begin{figure}[!t]
    \centering
    \includegraphics[width=\columnwidth]{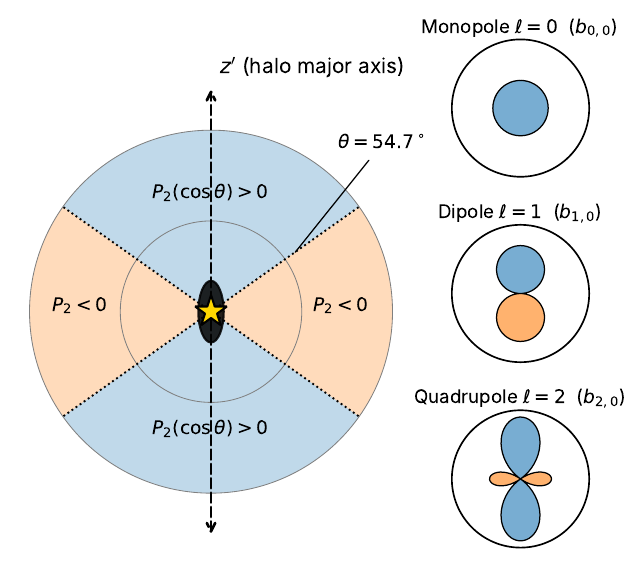}
    \caption{Schematic of the halo-by-halo multipolar bias. Left: a halo (star) with its major axis along $z'$. The shaded caps ($\theta<54.7^\circ$ from the major axis) and the equatorial band ($\theta>54.7^\circ$) have opposite signs of $P_2(\cos\theta)$. Right: angular patterns of $Y_{\ell 0}$ for $\ell=0$ (monopole), $\ell=1$ (dipole) and $\ell=2$ (quadrupole); blue and orange indicate positive and negative values. The monopole recovers the individual bias of \citet{paranjape2018}. Because of the factor $i^{\ell}$ in Eq.~(\ref{eq:Alm_real}), matter overdensity concentrated in the caps ($P_2>0$), i.e.,  elongated along the major axis, gives $b_{2,0}<0$, while matter overdensity in the equatorial band, i.e.,  flattened along it, gives $b_{2,0}>0$. }
    \label{fig:schematic}
\end{figure}

Using the Rayleigh expansion of the plane wave in spherical harmonics and integrating over $\hat{\bvec{k}}$, the continuum limit of Eq.~(\ref{eq:Alm_def}) for a tracer at $\bvec{x}_{\rm t}$ is

\begin{equation}
  A_{\ell m}\left[e^{-i\bvec{k}\cdot\bvec{x}_t},k\right]
  = i^{\ell}\sqrt{4\pi}\int_0^{\infty}\!\mathrm{d}r\,r^{2}\,
    j_\ell(kr)\,\Delta_{\ell m}(r\,|\,\bvec{x}_t),
  \label{eq:Alm_real}
\end{equation}
where $j_\ell$ is the spherical Bessel function of order $\ell$ and
\begin{equation}
  \Delta_{\ell m}(r\,|\,\bvec{x}_t)=\int\mathrm{d}\Omega_r\,
  \delta(\bvec{x}_t+\bvec{r})\,Y_{\ell m}(\hat{\bvec{r}})
  \label{eq:Delta_lm-def}
\end{equation}
is the multipole moment of the matter density contrast at distance $r$ from the tracer. The coefficient $A_{\ell m}$ is therefore the Fourier--Bessel transform of the halo-centric multipoles of the matter field: $\ell=0$ measures the mean overdensity around the tracer, $\ell=1$ a dipole (excess of matter on one side), and $\ell=2$ a quadrupole (matter elongated or flattened along the polar axis; see Fig.~\ref{fig:schematic}). For a statistically isotropic population in the simulation box frame, only the monopole survives in the ensemble average, so a non-vanishing mean of $b_{\ell,m}$ with $\ell>0$ requires a preferred frame correlated with the tracer environment, as discussed next.

\begin{figure*}[!t]
    \centering
    \includegraphics[width=1.0\textwidth]{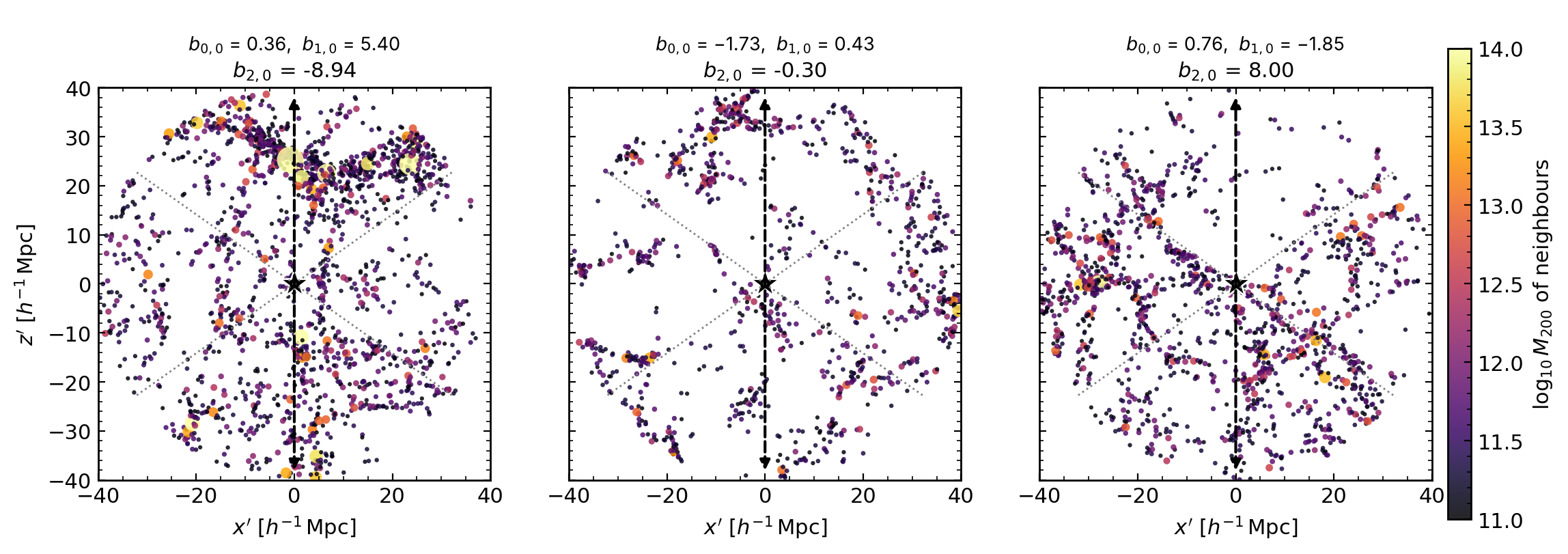}
    \caption{Large-scale environment of three halos with $12.3 \leq \log_{10}(M_{200}/h^{-1}\mathrm{M}_\odot) < 13.0$, seen in the frame of each halo, with the major axis along $z'$ (dashed arrow). From left to right: the halo with the most negative $b_{2,0}$, a halo with $b_{2,0}$ close to the median, and the halo with the most positive $b_{2,0}$ in that mass range. The star marks the halo and the points are its neighboring central halos ($M_{200}>10^{11}\,h^{-1}\mathrm{M}_\odot$) within $40\,h^{-1}\mathrm{Mpc}$ and inside a slab of $12\,h^{-1}\mathrm{Mpc}$ in $y'$. Color indicates $\log_{10}M_{200}$ and symbol size increases with mass. The dotted lines are at $54.7^\circ$ from the major axis, where $P_2(\cos\theta)=0$. The values of $b_{0,0}$, $b_{1,0}$ and $b_{2,0}$ of each halo are indicated above each panel.}
    \label{fig:maps}
\end{figure*}

\subsection{Halo frame and final expressions}
\label{sec:final}
 
The coefficients above refer to the Cartesian frame of the box. To measure anisotropy relative to the halo, we evaluate the spherical harmonics in the frame of each halo. Let $R_t$ be the rotation that takes a vector from the box frame to the frame of halo $t$, with the polar axis $\hat{\bvec{z}}'$ along the halo major axis $\bvec{e}_1$ (left panel of Fig.~\ref{fig:schematic}). We therefore rotate the wave vectors, $\hat{\bvec{k}}'=R_t\hat{\bvec{k}}$, and evaluate $Y_{\ell m}(\hat{\bvec{k}}')$.
 
Our final expressions are

\begin{align}
  A_{\ell m}(k;\bvec{x}_t,R_t) &=
  \sqrt{4\pi}\,\Big\langle e^{-i\bvec{k}\cdot\bvec{x}_t}\,
  \delta^{\ast}_{\rm DM}(\bvec{k})\,Y_{\ell m}(R_t\hat{\bvec{k}})
  \Big\rangle_k ,
  \label{eq:final_alm}\\[4pt]
  b_{\ell,m}(\bvec{x}_t;k_{\max}) &=
  \frac{\sum_{j,\,k_j<k_{\max}}N_{k_j}\,A_{\ell m}(k_j;\bvec{x}_t,R_t)}
       {\sum_{j,\,k_j<k_{\max}}N_{k_j}\,P_{\rm DM}(k_j)} ,
  \label{eq:final_blm}
\end{align}
where $\delta_{\rm DM}(\bvec{k})$ is the Fourier transform of the dark matter density field, $P_{\rm DM}(k_j)=\langle|\delta_{\rm DM}|^2\rangle_{k_j}$ is the matter power spectrum, and $N_{k_j}$ is the number of Fourier modes in the $j$-th spherical shell\footnote{The numerical implementation of the multipolar bias estimator is based on the \texttt{CosmiCCodes} library (\url{https://github.com/balaguera/CosmicCodes}), extended to include the computation of multipoles in the reference frame of each halo.}. For $\ell=m=0$, Eq.~(\ref{eq:final_blm}) reduces to the individual bias of Eq.~(1) in \citet{SotoSuarez2026}. The numerator and denominator are summed over the same set of modes, so the normalization by the matter power spectrum is common to all multipoles. Throughout this work, we adopt
$k_{\max}=0.2\,h\,\mathrm{Mpc}^{-1}$.
 
In this proof-of-concept work, we focus on the $m=0$ components,
which characterize the matter distribution relative to the halo
major axis and are invariant under rotations about this axis.
 
We validated the estimator on analytic, axisymmetric Gaussian density profiles (Appendix~\ref{app:test}): $b_{2,0}<0$ when the matter is elongated along the polar axis, $b_{2,0}>0$ when it is flattened along it, while the monopole is positive and similar in all cases. This sign convention follows from the factor $i^{\ell}$ in Eq.~(\ref{eq:Alm_real}): for $\ell=2$, $i^2=-1$, so an excess of matter in the caps around the major axis, where $P_2(\cos\theta)>0$, yields $b_{2,0}<0$ on the large scales used here, where $j_2(kr)>0$ (Fig.~\ref{fig:schematic}).

In the next section, we apply our multipolar bias estimator to halos, galaxies and other aspects of the cosmic web identified in numerical simulations of cosmological structure formation.  

\section{Multipolar bias in TNG300}
\label{sec:sims}

\subsection{Halos, galaxies and cosmic web classifications}
\label{sec:data}

Our analysis is based on the IllustrisTNG suite of
cosmological magnetohydrodynamical simulations (hereafter TNG; \citealt{Pillepich2018b,Pillepich2018,Nelson2018_ColorBim,Nelson2019,
Marinacci2018,Naiman2018,Springel2018}). TNG builds upon the original Illustris simulations \citep{Vogelsberger2014a,Vogelsberger2014b,Genel2014} and employs the moving-mesh code \textsc{AREPO} \citep{Springel2010}, which solves the magnetohydrodynamical equations using a finite-volume method on an adaptive Voronoi mesh. The physical processes implemented through sub-grid prescriptions include radiative metal cooling, star formation, chemical enrichment from Type II and Type Ia supernovae and AGB stars, as well as feedback from stellar populations and supermassive black holes. The galaxy
formation model was calibrated against a number of observational constraints, including the stellar mass function at $z=0$, the cosmic star formation rate density, halo gas fractions, galaxy size distributions, and the black hole--galaxy mass scaling relation.

Given our interest in the large-scale structure of the Universe, we focus on the $z=0$ snapshot of TNG300-1 (hereafter TNG300), which provides the largest cosmological volume within the TNG suite. The simulation evolves $2500^3$ dark matter particles and $2500^3$ initial gas cells within a periodic cubic box of side length $205\,h^{-1}\mathrm{Mpc}$. The corresponding mass resolutions are $4.0\times10^7\,h^{-1}\mathrm{M_\odot}$ and $7.6\times10^6\,h^{-1}\mathrm{M_\odot}$, respectively. TNG300 adopts a flat $\Lambda$CDM cosmology consistent with \cite{Planck2016}, characterized by $\Omega_{\rm m}=0.3089$, $\Omega_{\rm b}=0.0486$, $\Omega_\Lambda=0.6911$, $H_0=100\,h\,\mathrm{km\,s^{-1}\,Mpc^{-1}}$ with $h=0.6774$, $\sigma_8=0.8159$, and $n_{\rm s}=0.9667$.

Throughout this work, halo masses are expressed in terms of $M_{200}$, defined as the mass enclosed within a radius $R_{200}$ at which the mean enclosed density equals 200 times the critical density of the Universe. The stellar mass $M_*$ of each galaxy corresponds to the total mass of stellar particles associated with its subhalo. We identify central galaxies using the \texttt{GroupFirstSub} entry of each FoF group. Following \citet{SotoSuarez2026}, we select central galaxies with $M_*>10^{8.33}\,h^{-1}\mathrm{M_\odot}$ residing in halos with $M_{200}\geq10^{11}\,h^{-1}\mathrm{M_\odot}$, yielding a sample of 203\,844 galaxies. Galaxy colors are obtained from the $g$ and $r$ photometric bands available in the IllustrisTNG database \citep{Nelson2018_ColorBim}.

The orientation of each halo is determined from its unweighted shape tensor,
\begin{equation}
    S_{ij} = \sum_p \Delta x_{p,i}\,\Delta x_{p,j},
\end{equation}
where the sum runs over the dark matter particles gravitationally bound to the subhalo, and $\Delta\mathbf{x}_p$ denotes the particle position relative to the subhalo center of mass. The major axis $\mathbf{e}_1$ is defined by the eigenvector associated with the largest eigenvalue of $S_{ij}$.

To compute the multipole biases, we use the dark matter density field constructed from the particles of the TNG300-3 simulation on a cubic grid of $512^3$ cells, with a spatial resolution of $0.40\,h^{-1}\mathrm{Mpc}$ per cell, using a nearest-grid-point (NGP) mass assignment scheme. 

To classify each galaxy according to its cosmic web environment, we make use of the \textsc{DisPerSE} structure finder. \textsc{DisPerSE} is based on discrete Morse theory and assumes that the cosmic web can be adequately described within a mathematical framework known as the Morse complex, in which a set of manifolds can be associated with the different cosmic web structures. The method first computes the density field from a discrete tracer distribution, in this case galaxies, using the Delaunay Tessellation Field Estimator (DTFE; see \citealt{vandeWeygaert&Schaap2009}). It then identifies the critical points of the density field, namely maxima, minima, and saddle points, together with their associated manifolds, which define the different components of the cosmic web, corresponding to peaks, voids, walls, and
filamentary structures. Filaments are defined as sets of segments connecting maximum-density critical points to saddle points, following the ridges of the density field.

To identify filaments in TNG300, we adopt a \textsc{DisPerSE} implementation similar to that of \citet{Galarraga2020}. The robustness of the resulting filamentary skeleton has been assessed following the methodology of \citet{Galarraga2024}, and the same skeleton has been used in several studies of the cosmic web \citep[e.g.,][]{Rodriguez2025, Palma2026, SotoSuarez2026}. We adopt a $3\sigma$ persistence threshold on a smoothed DTFE density field constructed from galaxies with $M_* \geq 10^{8.83}\,{h^{-1}\rm M_\odot}$.

Following the environmental classification scheme of \citet{GalarragaEspinosa2023}, we classify galaxies into four cosmic web environments. Galaxies in nodes are those residing within $R_{200}$ of the center of massive FoF halos with $M_{200}>10^{13.53}\,h^{-1}\rm M_\odot$, while those located within a spherical shell extending from $R_{200}$ to $3R_{200}$ around these halos are classified as node outskirts. Galaxies lying within $1.35\,h^{-1}\mathrm{Mpc}$ of a \textsc{DisPerSE} filament are classified as filament galaxies. The remaining galaxies are grouped into a category referred to as ``others'', which comprises galaxies in voids and walls. This classification is performed hierarchically in the order described above, ensuring that each galaxy is assigned to a single environment. Table~\ref{tab:envs_catalogs} summarizes the number of galaxies in each environment and their corresponding halo mass ranges.

\begin{table}
    \caption{Main characteristics of the final environmental catalog.}
    \label{tab:envs_catalogs}
    \centering
    {
    \scriptsize
    \begin{tabular}{c c c c c c}    
    \hline\hline 
    \textsc{DisPerSE} & $N_{\mathrm{gal}}$ & $M_{\mathrm{200,\ min}}$ & $M_{\mathrm{200,\ mean}}$ & $M_{\mathrm{200,\ max}}$ \\
    \ classification & & [$h^{-1}M_{\odot}$] & [$h^{-1}M_{\odot}$] & [$h^{-1}M_{\odot}$] \\ 
    \hline\hline
    Others (voids and walls) & 161801 & 10$^{11.00}$ & 10$^{11.71}$ & 10$^{13.53}$ \\
    Nodes & 701 & 10$^{13.53}$ & 10$^{13.93}$ & 10$^{15.02}$ \\
    Node outskirts & 4859 & 10$^{11.00}$ & 10$^{11.68}$ & 10$^{13.44}$ \\
    Filaments & 36483 & 10$^{11.00}$ & 10$^{12.19}$ & 10$^{13.53}$ \\
    \hline
    \end{tabular}
    }
  \tablefoot{
    Column 1: Environmental classification; 
    Column 2: total number of galaxies;  
    Column 3: minimum value of halo masses; 
    Column 4: mean value of halo masses; 
    Column 5: maximum value of halo masses.    
  }   
\end{table}

\subsection{Multipole biases of TNG300 halos}
\label{sec:halos} 

To illustrate what $b_{2,0}$ measures for individual objects, and for direct comparison with Fig.~\ref{fig:schematic}, Fig.~\ref{fig:maps} shows the large-scale environment of three halos in TNG300 (Sect.~\ref{sec:data}) with $12.3\leq\log_{10}(M_{200}/h^{-1}\mathrm{M}_\odot)<13.0$, seen in the frame of each halo, with the major axis along $z'$. The panels show, from left to right, the halo with the most negative $b_{2,0}$ in this mass range, a halo with $b_{2,0}$ close to the median, and the halo with the most positive $b_{2,0}$. As in Fig.~\ref{fig:schematic}, the dotted lines at $54.7^\circ$ from the major axis, where $P_2(\cos\theta)=0$, separate the regions that contribute negatively (cones around the major axis) and positively (the equatorial region) to $b_{2,0}$.

The halo with $b_{2,0}=-8.94$ sits below a massive structure located $\approx25\,\hMpc$ along its major axis, which includes neighbors with $M_{200}\approx10^{14}\,\Msun$. Most of its massive neighbors lie inside the cones around the major axis: the matter around this halo is strongly elongated along it. The halo with $b_{2,0}=-0.30$ shows no dominant structure; its neighbors are mostly low-mass halos, distributed fairly evenly in angle, and the quadrupole is close to zero. In contrast, the halo with $b_{2,0}=+8.00$ lies in a filament that runs at a large angle to its major axis, with most of its neighbors in the equatorial region. In this case, the major axis of the halo is misaligned with its surrounding structure and the quadrupole is positive. These examples also show that individual values of $b_{2,0}$ span a wide range (from $\approx -9$ to $+8$ in this mass bin), much wider than the mean values discussed in Sect.~\ref{sec:results}; for the full sample, the standard deviation of the individual values is $\sigma=1.7$, compared to a mean of $-0.16$.

\begin{figure*}[t]
  \centering
  \includegraphics[width=0.92\textwidth]{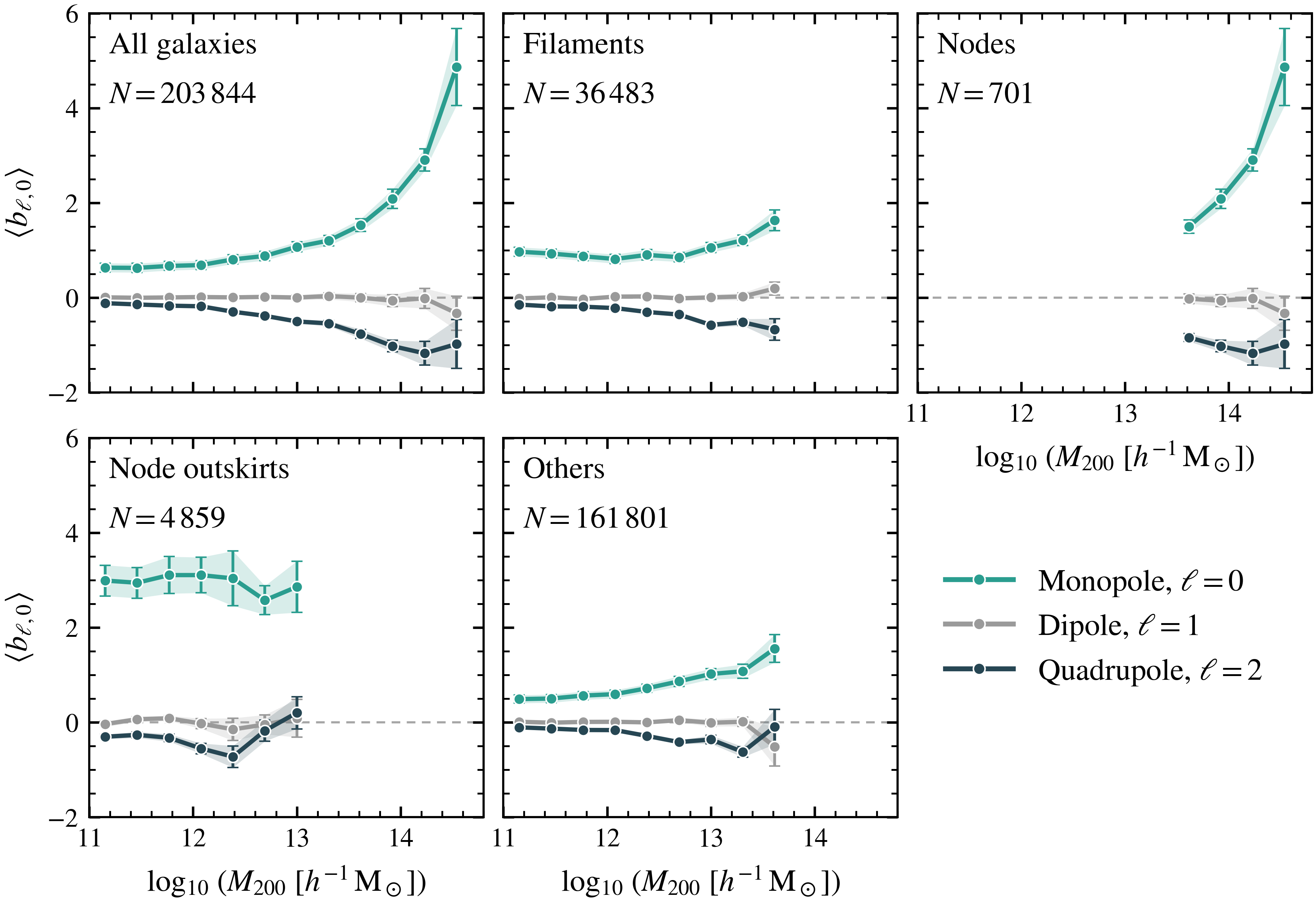}
  \caption{Mean multipole biases $b_{\ell,0}$ as a function of halo mass for central galaxies in TNG300: monopole ($\ell=0$, teal), dipole ($\ell=1$, grey) and quadrupole ($\ell=2$, dark blue). The panels show the full sample and the cosmic web environments of Sect.~\ref{sec:data}, with the number of galaxies in each panel. Error bars and shaded bands are jackknife errors of the mean in each mass bin, computed by dividing the simulation box into $4^3$ sub-volumes. Note that these are errors on the mean: the distributions of individual values are much broader, with a width of $\sigma\approx1.6$--$1.8$ that is nearly independent of halo mass (see Sect.~\ref{sec:results}).}
  \label{fig:tng}
\end{figure*}

The panels of Fig.~\ref{fig:maps} also indicate the monopole and the dipole of each halo. Interestingly, individual dipoles are not zero, and can be large: the halo with $b_{2,0}=-8.94$ has $b_{1,0}=5.40$, reflecting that the massive structure lies mainly on one side of the halo along its major axis, while the halo with $b_{2,0}=+8.00$ has $b_{1,0}=-1.85$. A non-zero dipole is expected for any individual halo whose surroundings are not symmetric with respect to its center. However, since the major axis is defined only up to a sign, the sign of $b_{1,0}$ is arbitrary, and the dipole is expected to vanish when averaged over a population of halos (Sect.~\ref{sec:results}). The monopoles also illustrate that the monopole and the quadrupole carry different information: the halo with the most negative quadrupole has a moderate monopole ($b_{0,0}=0.36$), while the halo with $b_{2,0}\approx0$ is anti-biased ($b_{0,0}=-1.73$).

\subsection{Multipole biases of TNG300 galaxies}
\label{sec:results}

In this section, we explore the dependence of the multipole biases on halo mass and cosmic web environment for the sample of central galaxies in TNG300. For each galaxy, we compute the monopole ($b_{0,0}$), dipole ($b_{1,0}$), and quadrupole ($b_{2,0}$) using Eq.~(\ref{eq:final_blm}), defining the polar axis along the major axis of its host halo (Sect.~\ref{sec:final}). Figure~\ref{fig:tng} shows the mean multipole biases as a function of halo mass, both for the full galaxy sample and separately for each of the cosmic web environments defined in Sect.~\ref{sec:data}. By construction, all central galaxies hosted by halos with $M_{200}>10^{13.53}\,\Msun$ are classified as node galaxies, and hence the corresponding trends coincide with those of the full sample above this mass threshold. It is worth emphasizing that these mean trends emerge from a broad distribution of individual multipole biases, as illustrated in Fig.~\ref{fig:maps}.

\paragraph{Monopole.}
Because $b_{0,0}$ is the individual bias, it increases with halo mass in the full sample, from $\approx0.6$ at $M_{200}\simeq10^{11}\,\Msun$ to $\approx4.9$ in the highest-mass bin ($M_{200}\simeq10^{14.5}\,\Msun$). At fixed mass it is highest in the denser environments: in node outskirts it stays at $\approx3$ over $10^{11}$--$10^{12.5}\,\Msun$, well above filaments ($\approx1$) and
voids and walls ($\approx0.5$--1), consistent with the enhanced bias of node outskirts reported by \citet{SotoSuarez2026}. The mean over the full sample is $\langle b_{0,0}\rangle=0.665\pm0.004$.
 
\paragraph{Dipole.}
The dipole $b_{1,0}$ scatters around zero at all masses and in all environments, and is consistent with zero within the uncertainties over most of the mass range ($\langle b_{1,0}\rangle=0.005\pm0.004$ for the full sample). Its uncertainty grows at the high-mass end, where the number of objects is small. This vanishing mean contrasts with the individual dipoles, which can be large (Fig.~\ref{fig:maps}): it arises because the polar axis is defined only up to a sign, so that the sign of $b_{1,0}$ is arbitrary for each halo and the individual values cancel out in the average. The vanishing dipole therefore provides a useful consistency check of the estimator.
 
\paragraph{Quadrupole.}
The quadrupole $b_{2,0}$ is negative over most of the mass range in all environments, with a full-sample mean $\langle b_{2,0}\rangle=-0.157\pm0.004$, and its amplitude grows with halo mass: for the full sample it goes from $\approx-0.1$ at $10^{11}\,\Msun$ to $\approx-1.2$ at $10^{14.2}\,\Msun$. Galaxies in nodes, which correspond to massive halos, have $b_{2,0}\approx-0.9$ to $-1.2$, and filaments reach $\approx-0.7$ at $10^{13.6}\,\Msun$. In node outskirts
the quadrupole is negative at low masses ($\approx-0.3$ to $-0.7$) and compatible with zero in the last bins, where the error bars are large. As shown by the tests of Appendix~\ref{app:test}, $b_{2,0}<0$ means that the matter distribution around these halos is, on average, elongated along the halo major axis. This is the halo-by-halo counterpart of the enhanced halo--matter clustering along the major axis of halos found by \citet{Faltenbacher2012}, which we discuss in Sect.~\ref{sec:disc}. 

The distributions of individual multipole biases are broad, with similar
widths for the three multipoles: for the full sample, the standard
deviations are $\sigma = 1.79$, $1.63$ and $1.67$ for $b_{0,0}$, $b_{1,0}$
and $b_{2,0}$, respectively (16th--84th percentile ranges of
$[-0.92, 2.20]$, $[-1.43, 1.44]$ and $[-1.69, 1.38]$). These widths are
nearly independent of halo mass, ranging from $\approx 1.6$ to
$\approx 1.8$ over $10^{11}$--$10^{14}\,h^{-1}\,\mathrm{M}_\odot$, with a
mild increase to $\approx 2.0$ in the highest-mass bin, where the number
of objects is small. Since the width is approximately constant while the
mean quadrupole grows with mass, the systematic asymmetry becomes
increasingly prominent for massive halos: $|\langle b_{2,0}\rangle|/\sigma$
increases from $\approx 0.06$ at $10^{11}\,h^{-1}\,\mathrm{M}_\odot$ to
$\approx 0.6$ at $10^{14}\,h^{-1}\,\mathrm{M}_\odot$. At low masses, the
negative mean is therefore a small shift of a broad distribution, which
is nonetheless detected at high significance given the size of the sample.

\begin{figure}
    \centering
    \includegraphics[width=1.0\linewidth]{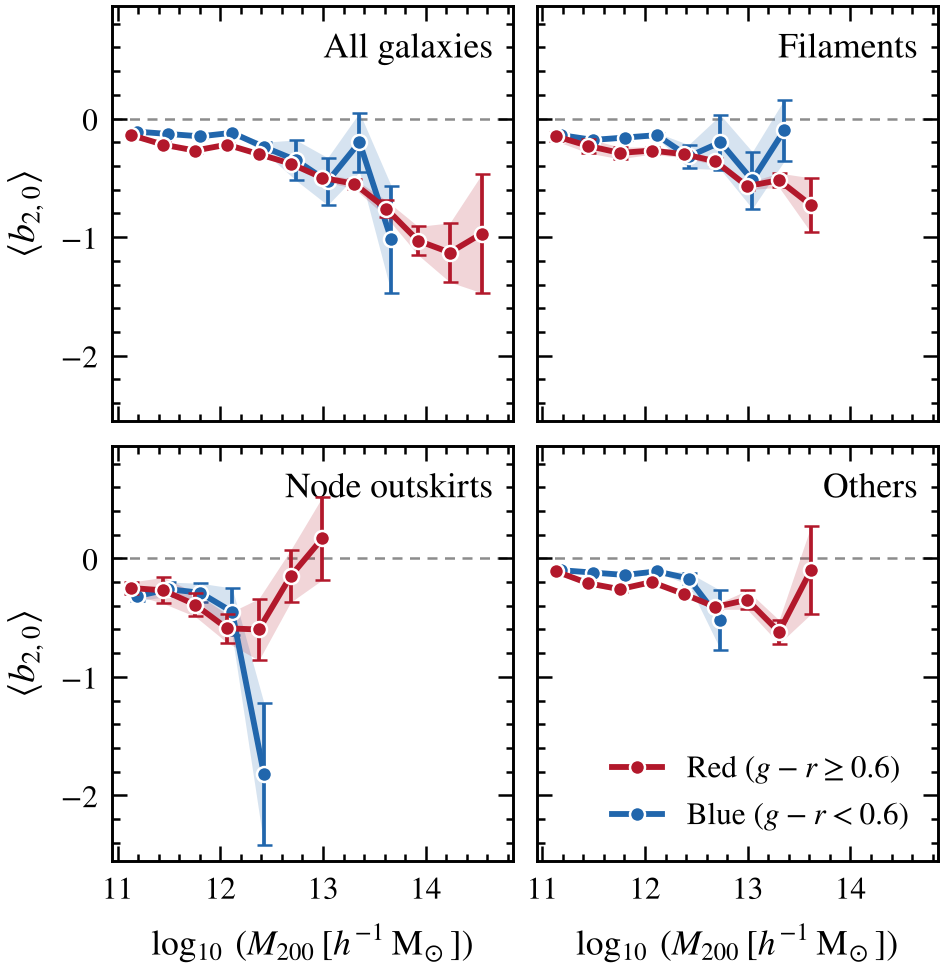}
    \caption{Mean quadrupole bias $b_{2,0}$ as a function of halo mass for red ($g-r \geq 0.6$) and blue ($g-r < 0.6$) central galaxies in TNG300, for the full sample and for galaxies split by the cosmic web environments of Sect.~\ref{sec:data}. Error bars are jackknife errors of the mean in each mass bin, computed by dividing the simulation box into $4^3$ sub-volumes.}
    \label{fig:color}
\end{figure}

\paragraph{Dependence on galaxy color.}
Figure~\ref{fig:color} shows the mean quadrupole $b_{2,0}$ as a function of halo mass for red ($g-r\geq0.6$; $37\,352$ galaxies) and blue ($g-r<0.6$; $166\,492$ galaxies) central galaxies, for the full sample and for galaxies split by cosmic web environment. Overall, the color dependence is weak. Both populations show negative quadrupoles whose amplitude grows with halo mass, so the matter around both red and blue centrals is, on average, elongated along the halo major axis.

At low masses ($10^{11}$--$10^{12.5}\,\Msun$), red centrals show a slightly more negative quadrupole than blue centrals in the full sample ($b_{2,0}\approx-0.2$ to $-0.3$ for red, compared to $\approx-0.1$ to $-0.15$ for blue). This difference is small but systematic, and it is also present in filaments and in voids and walls. Above $\approx10^{13}\,\Msun$, blue centrals become rare, their mean values become noisy, and the two populations are consistent within the uncertainties. In node outskirts, red and blue centrals follow similar trends up to $\approx10^{12.1}\,\Msun$ ($b_{2,0}\approx-0.3$). The very negative value of blue centrals at $\approx10^{12.4}\,\Msun$ ($b_{2,0}\approx-1.8$) corresponds to a single bin with large uncertainties, and should not be over-interpreted.

This result is qualitatively consistent with intrinsic alignment studies, which find that red galaxies show a significant alignment with the surrounding large-scale structure, while the alignment of blue galaxies is much weaker or consistent with zero, both in observations \citep{Hirata2007, Joachimi2011, Mandelbaum2011, Singh2015, Johnston2019} and in hydrodynamical simulations \citep{Chisari2015}. Note, however, that our measurement uses the major axis of the host halo rather than the shape of the galaxy, so the difference we find may reflect the orientation of the halos of red and blue centrals with respect to their surrounding matter distribution, independently of the alignment between galaxies and their halos.

\paragraph{Dependence on filament length.}
In \citet{SotoSuarez2026} we found that the mean individual bias of the galaxies in a filament decreases with filament length, from $\approx1.4$ in short filaments to $\approx-0.5$ in long ones, and showed that this relation reflects the average large-scale density sampled by filaments of different length. To test whether the anisotropy around halos shows a similar dependence, we follow the same procedure: each galaxy in filaments is assigned to its closest \textsc{DisPerSE} filament, and we compute the mean quadrupole of each filament,
\begin{equation}
  \langle b_{2,0}\rangle_{\rm fil}=\frac{1}{N_{\rm G,fil}}\sum_{i=1}^{N_{\rm G,fil}}b_{2,0}(\bvec{x}_i),
  \label{eq:b20_fil}
\end{equation}
where $N_{\rm G,fil}$ is the number of galaxies associated with a given filament. Following \citet{SotoSuarez2026}, we restrict our analysis to filaments with $L_{\rm fil}<40.6\,\hMpc$ to avoid the limited statistics at the high end of the filament length
distribution. Our final sample thus comprises 8482 distinct filaments, each associated with at least one galaxy.

\begin{figure}
    \centering
    \includegraphics[width=\columnwidth]{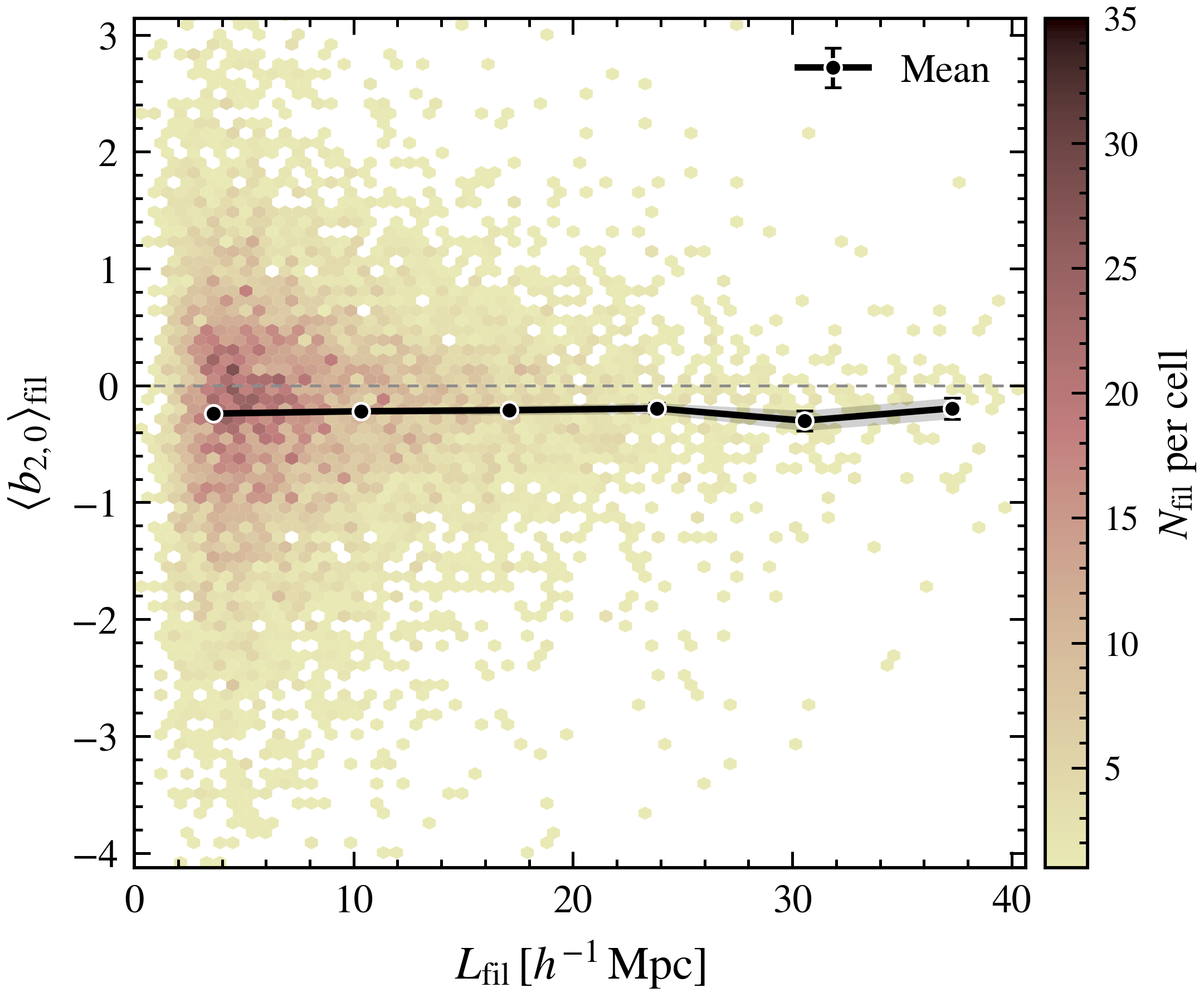}
    \caption{Mean quadrupole bias of individual filaments, $\langle b_{2,0}\rangle_{\rm fil}$, as a function of filament length. Hexagonal bins show the distribution of filaments, colored by the number of filaments per cell. The black curve shows the mean trend, with jackknife errors.}
    \label{fig:b20_Lfil}
\end{figure}

Figure~\ref{fig:b20_Lfil} shows $\langle b_{2,0}\rangle_{\rm fil}$ as a function of filament length. In contrast with the monopole, the mean quadrupole is approximately independent of filament length, remaining close to $\approx -0.2$ over most of the range in $L_{\rm fil}$. The longest filaments show a mild dip in $\langle b_{2,0}\rangle_{\rm fil}$ around $L_{\rm fil}\sim30\,\hMpc$, but the associated uncertainties are larger in this regime. As for individual halos (Fig.~\ref{fig:maps}), the values for individual filaments are broadly distributed, spanning from $\approx -4$ to $\approx 3$. 

\begin{figure}
    \centering
    \includegraphics[width=1\linewidth]{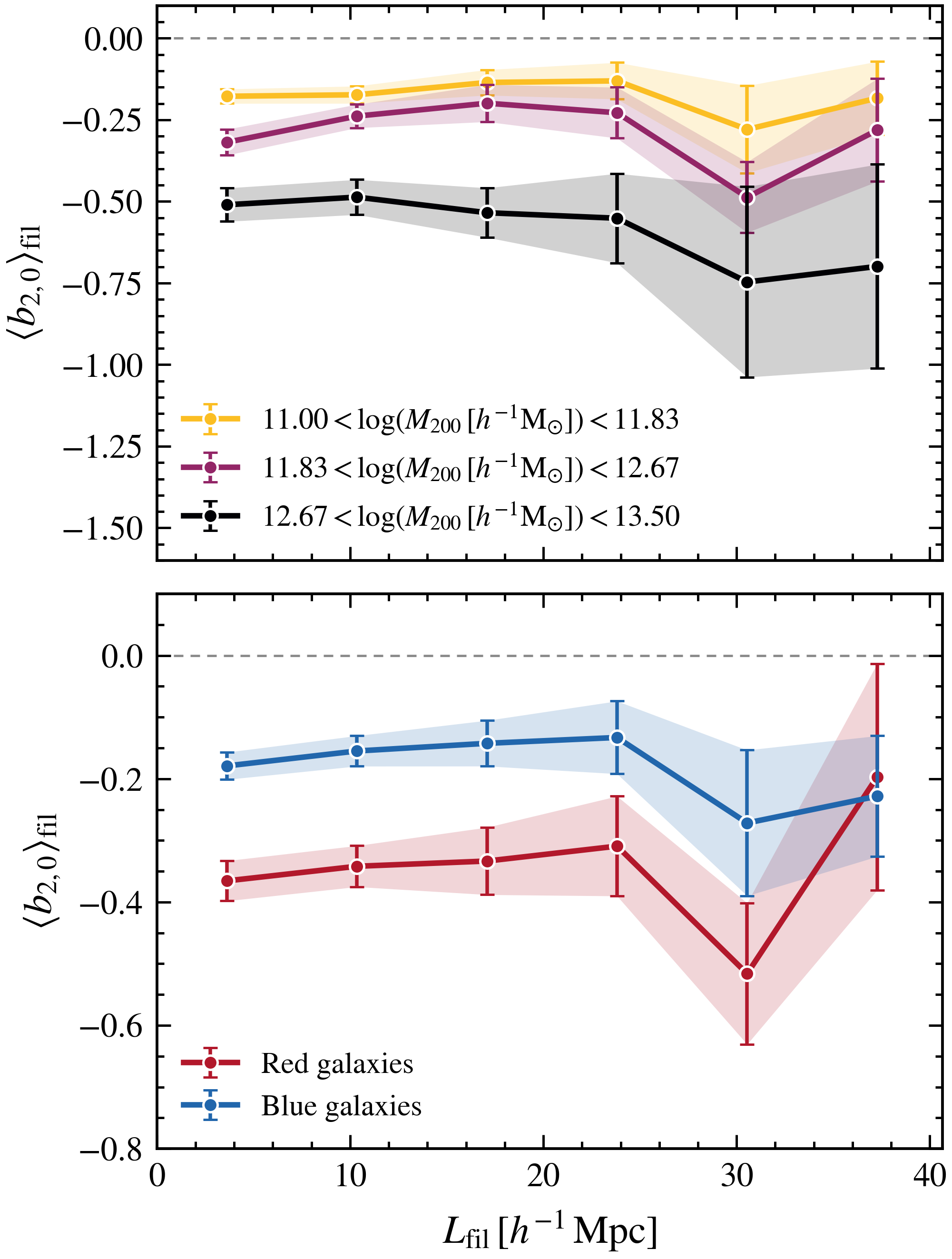}
    \caption{Mean quadrupole bias of filaments, $\langle b_{2,0}\rangle_{\rm fil}$, as a function of filament length. \textit{Top:} separated by halo mass, where the different curves correspond to three halo-mass intervals, as indicated in the legend. \textit{Bottom:} computed using only the red (red) or blue (blue) central galaxies, separated at $g-r=0.6$. Error bars show jackknife errors.}
    \label{fig:b20_Lfil_mass_color}
\end{figure}

To assess whether the weak dependence on filament length is affected by halo mass or galaxy color, we repeat the analysis in three bins of halo mass and separately for red and blue galaxies, as shown in the top and bottom panels of Fig.~\ref{fig:b20_Lfil_mass_color}, respectively. While more massive halos exhibit systematically more negative quadrupole values, no clear dependence on filament length is found within the individual mass bins. A decrease in $\langle b_{2,0}\rangle_{\rm fil}$ is apparent around $L_{\rm fil}\sim30\,\hMpc$, although the larger uncertainties in this regime prevent us from drawing firm conclusions. Regarding galaxy color, red galaxies generally exhibit more negative quadrupole values than their blue counterparts, with a difference of $\approx 0.2$ over most of the filament length range, consistent with the color dependence discussed above. Overall, these results suggest that, unlike the monopole, the quadrupole is more sensitive to halo mass than to filament length, highlighting the complementary information encoded in the two multipoles about the large-scale matter distribution.

\section{Interpretation and discussion}\label{sec:disc}

The negative quadrupole found in Sect.~\ref{sec:results} is the halo-by-halo counterpart of the enhanced halo--matter clustering along the major axis of halos reported by \citet{Faltenbacher2012}, and of the alignment signal observed along the major axis of massive galaxies \citep{Li2013}. In both cases, the signal reflects the fact that halos are not randomly oriented with respect to their surroundings: their major axes tend to point along the direction in which matter is preferentially distributed. This is the same physics that produces the intrinsic alignments of galaxies and clusters \citep{Binggeli1982, IAguide2024}, which can be understood as arising from the large-scale tidal field \citep{Papai2013, Okumura2019, Okumura2025}. The increase of $|b_{2,0}|$ with halo mass, and its largest values in nodes and filaments, are consistent with this picture: massive halos sit at the convergence points of the cosmic web, where the tidal field is strongest and most coherent.

An important aspect of this measurement is its order in perturbation theory. As discussed in Sect.~\ref{sec:intro}, the effect of the tidal shear on halo abundances is second order, and therefore small compared to the dependence on density. In contrast, $b_{2,0}$ is linear in the matter density field (Eqs.~\ref{eq:Alm_real} and \ref{eq:final_blm}); its mean is non-zero only because the halo orientation is correlated with the surrounding tidal field. The multipolar bias estimator therefore provides access to the tidal environment of halos through a quantity that is not obviously higher order, which is the main motivation of this work.

The vanishing dipole is an important consistency check: since the major axis is defined only up to a sign, $b_{1,0}$ should average to zero, as observed in all environments and at all masses. The analytic Gaussian profiles of Appendix~\ref{app:test} confirm the sign convention of the quadrupole, and the individual examples of Fig.~\ref{fig:maps} show that large negative and positive values of $b_{2,0}$ correspond to matter concentrated along and perpendicular to the major axis, respectively.

The comparison between the monopole and the quadrupole shows that they carry different information. In \citet{SotoSuarez2026}, the mean individual bias of filament galaxies decreases strongly with filament length, a trend driven by the average large-scale density sampled by filaments of different length. The quadrupole, instead, is approximately independent of filament length (Fig.~\ref{fig:b20_Lfil}). This suggests that the monopole traces the density of the large-scale environment, while the quadrupole traces the alignment of halos with their local tidal field. The behavior of the quadrupole in node outskirts at higher masses, where it becomes compatible with zero, may indicate that close to massive nodes the dominant anisotropy is set by the direction towards the node rather than by the orientation of the halo itself, although the uncertainties are large in this regime.

The color dependence of the quadrupole is weak, with red centrals showing a slightly more negative quadrupole than blue centrals at low masses. This is in qualitative agreement with intrinsic alignment studies, in which red galaxies show much stronger alignments than blue galaxies \citep[e.g.,][]{Joachimi2011, Mandelbaum2011, Johnston2019}. Since our measurement uses the halo major axis, this suggests that part of the difference between red and blue galaxies may already be present in the orientation of their host halos with respect to the surrounding matter. The small amplitude of the effect, however, indicates that the anisotropy of the matter distribution around halos is mostly set by halo mass and environment, with galaxy properties playing a secondary role.

The multipolar bias estimator opens several applications. The most direct one is the construction of observational analogs of the estimator. This requires replacing the halo major axis with the projected shape of the central galaxy or group, and the matter density field with the galaxy density field or a reconstruction of the matter field, such as weak lensing maps, while accounting for redshift-space distortions and the survey geometry. This is analogous to how the alignment signal found by \citet{Faltenbacher2012} in simulations was measured in galaxy surveys by \citet{Li2013}. The misalignment between galaxies and their host halos will dilute the signal, and simulations such as TNG300 provide a direct prediction of this dilution. Since $b_{2,0}$ measures, object by object, how strongly a tracer is aligned with its surrounding matter distribution, it could also be used to identify the populations that contribute most to intrinsic alignments, which are a major systematic in weak lensing surveys \citep{IAguide2024}. Like the individual bias, $b_{2,0}$ is a property assigned to each object, so it can be used as an additional environmental variable in studies of secondary bias, in extended halo occupation models, or as an input feature in machine-learning approaches to the galaxy--halo connection. It also provides a continuous, scale-dependent measure of the anisotropy around each tracer, complementary to topological cosmic web classifications such as \textsc{DisPerSE}. Finally, because the quadrupole responds to the tidal field rather than to the density, combining it with the monopole could help constrain tidal bias terms in perturbative models of galaxy clustering, and splitting samples according to $b_{2,0}$ could be exploited in multi-tracer analyses.

The multipolar bias estimator can also be applied to cosmic voids, extending the analyses of \citet{MonteroDorta2025a} and \citet{Alfaro2026}. These works showed that the individual bias of galaxies, $b_{0,0}$, increases with distance to the void center, defining a void bias profile, that galaxies in S-type voids are more biased than those in R-type voids at all distances, and that this profile is recovered with different void finders. A natural extension is to choose, for each galaxy in or around a void, the polar axis along the direction to the void center. The quadrupole would then measure whether the matter around each galaxy is preferentially distributed along the radial direction or tangentially, along the void boundary, turning the void bias profile into a profile of anisotropy. In this case, unlike for the halo major axis, the polar axis has a well-defined sign, so the dipole $b_{1,0}$ would no longer vanish on average and would measure the asymmetry of the matter distribution towards and away from the void center. Alternatively, voids themselves can be treated as tracers, with the polar axis along their major axis, to quantify the anisotropy of the matter distribution around voids and its connection with void shapes and the surrounding tidal field.

Natural extensions of this work include the $m\neq0$ multipoles, which measure the anisotropy with respect to the intermediate and minor axes of halos; higher multipoles such as $\ell=4$; the dependence on redshift; and the use of other tracers or reference axes, such as the spin of the halo or the direction of the closest filament.

\section{Conclusions}
\label{sec:conclusions}

We have introduced the multipolar bias, a new estimator that generalizes the object-by-object bias estimator of \citet{paranjape2018} to include directional information, by weighting the cross-correlation between each tracer and the matter density field with spherical harmonics defined in the frame of the tracer. We presented a proof-of-concept application to central galaxies in the TNG300 simulation, with the polar axis along the halo major axis. Our main conclusions are:

\begin{itemize}
    \item The monopole, $b_{0,0}$, recovers the individual bias, which increases with halo mass and is highest in node outskirts at fixed mass.
    \item The dipole, $b_{1,0}$, is consistent with zero at all masses and in all environments, as expected from the symmetry of the halo major axis.
    \item The quadrupole, $b_{2,0}$, is negative in all environments, indicating that the matter around halos is, on average, elongated along their major axis. Its amplitude increases with halo mass, from $b_{2,0}\approx-0.1$ at $M_{200}\simeq10^{11}\,\Msun$ to $\approx-1.2$ at $\simeq10^{14.2}\,\Msun$.
    \item Individual values of $b_{2,0}$ are broadly distributed, so the mean signal reflects a systematic asymmetry of a broad distribution rather than a property shared by every halo.
    \item The dependence of the quadrupole on galaxy color is weak, with red centrals showing a slightly more negative quadrupole than blue centrals at low masses.
    \item Unlike the monopole, the mean quadrupole of filament galaxies shows no clear dependence on filament length, indicating that the monopole and the quadrupole trace different aspects of the large-scale environment: density and tidal alignment, respectively.
\end{itemize}

The multipolar bias estimator provides a simple, halo-by-halo measure of the large-scale anisotropy around halos that is linear in the matter density field. The construction of observational analogs based on galaxy shapes and the galaxy density field, and its use as a tracer-level probe of intrinsic alignments and of the tidal environment, are promising directions for future work.

\begin{acknowledgements}

CASS acknowledges financial support from ANID-Subdirección de Capital Humano/Doctorado Nacional/2026-21262482. ADMD and CASS also acknowledge support from the Universidad Técnica Federico Santa María through the Proyecto Interno Regular \texttt{PI\_LIR\_25\_04}. AP gratefully acknowledges hospitality at the University of Pennsylvania during Spring 2025 and at the University of Vienna during Fall 2026.
RKS is grateful to the members of IUCAA for their hospitality during Spring 2026, and to the University of Genova and the IFPU, Trieste during Summer 2026. CASS gratefully acknowledges the emotional support and companionship provided by her dog, Dinky. The authors used Claude (Anthropic) to assist with language editing and with drafting parts of the text. All content was reviewed and verified by the authors, who take full responsibility for it.

\end{acknowledgements}

\bibliographystyle{aa} 
\bibliography{references}

\begin{appendix}
\nolinenumbers

\section{Validation on analytic Gaussian profiles}
\label{app:test}

\begin{figure*}[!b]
  \centering
  \includegraphics[width=\textwidth]{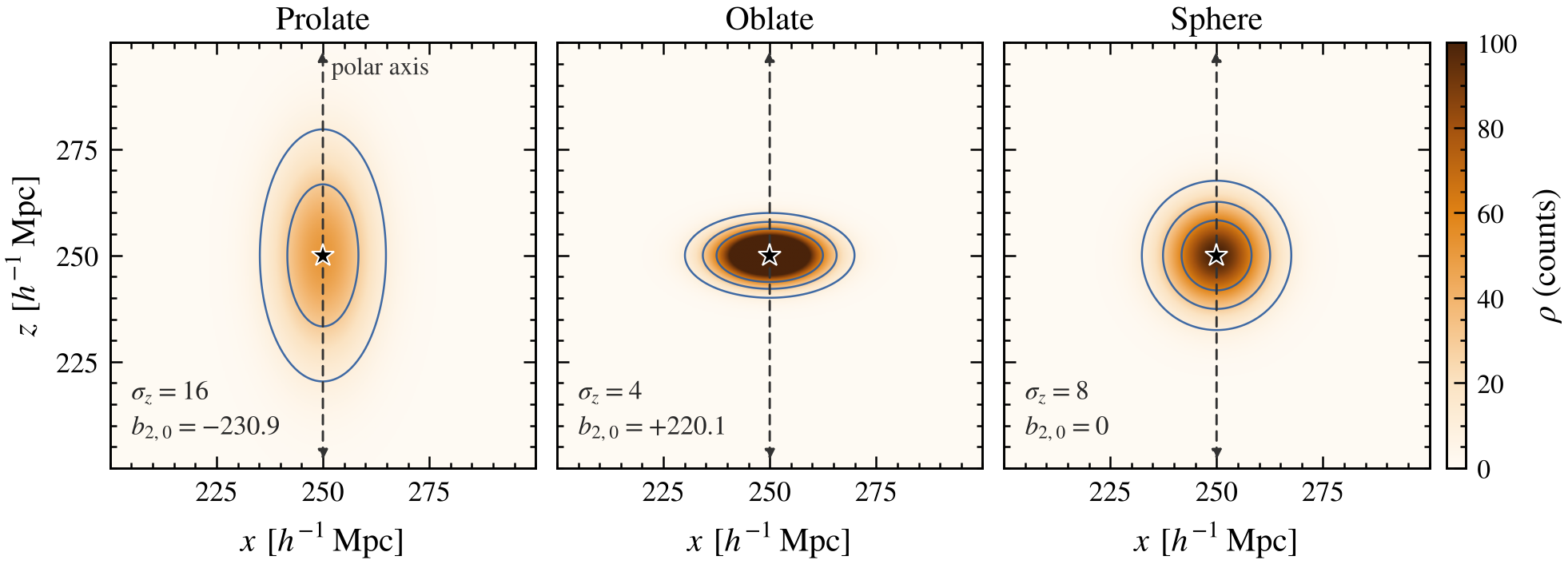}
  \caption{Analytic test fields: prolate (elongated along $z$), oblate
  (flattened along $z$) and spherical (isotropic control) Gaussian
  profiles with equal total excess mass. Each panel shows the $x$--$z$
  slice through the center of the profile; the star marks the tracer and
  the dashed arrow is the polar axis, $z$. Blue contours show $\rho=10$,
  $30$ and $60$; the color scale saturates at $\rho=100$. The quadrupole
  $b_{2,0}$ of each profile is indicated.}
  \label{fig:gauss}
\end{figure*}

Before applying the estimator to TNG300, we check its sign and symmetry properties on analytic density fields, where the expected result is
known. We build three axisymmetric Gaussian overdensities on a $256^3$ grid in a periodic box of $500\,\hMpc$,
\begin{equation}
  \frac{\rho(\bvec{x})}{\rho_{\rm b}} = 1 + A\exp\!\left[-\frac{x^2+y^2}{2\sigma_\perp^2}
  -\frac{z^2}{2\sigma_z^2}\right],
  \label{eq:gauss}
\end{equation}
where $\rho_{\rm b}$ is a uniform background and the density contrast is $\delta\equiv \rho/\bar{\rho}-1$. The transverse width is $\sigma_\perp=8\,\hMpc$ and the width along the polar axis is $\sigma_z=16$, $4$, and $8\,\hMpc$ for the prolate (elongated along $z$), oblate (flattened along $z$) and spherical (isotropic control) profiles, respectively. The peak amplitude $A$ is scaled as $A\propto\sigma_z^{-1}$ ($A=50$, $200$ and $100$) so that the three fields carry the same total excess mass and differ only in shape (Fig.~\ref{fig:gauss}). A single tracer is placed at the center of each profile and the rotation is the identity, so that the symmetry axis of the profile is the polar axis.
 
For $k_{\max}=0.5\,h\,\mathrm{Mpc}^{-1}$, the estimator returns $b_{2,0}=-230.9$ for the prolate profile and $b_{2,0}=+220.1$ for the oblate one, while the monopole is positive and similar in the three cases, $b_{0,0}=433.8$, $398.1$, and $431.0$ for the prolate, oblate and spherical profiles. Thus $b_{2,0}<0$ for matter elongated along the polar axis and $b_{2,0}>0$ for matter flattened along it. 

For the spherical control, $b_{2,0}$ vanishes to numerical precision, as expected for an isotropic profile on a cubic grid. For the three profiles, the dipole also vanishes, since they are symmetric with respect to the plane $z=0$. These tests confirm that the estimator recovers both the sign and the symmetry properties of the anisotropy of the matter distribution around the tracer, with the sign convention discussed in Sect.~\ref{sec:final}.

The Fourier transform of the profile of Eq.~(\ref{eq:gauss}), centered at ${\bf x}_0$, is
\begin{equation}
  \tilde\rho({\bf k}) \;=\; \rho_{\rm b}\,A\,(2\pi)^{3/2}\sigma_\perp^2\sigma_z\,
  e^{-i{\bf k}\cdot{\bf x}_0}\,
  \exp\!\left[-\tfrac12 k_\perp^2\sigma_\perp^2-\tfrac12 k_z^2\sigma_z^2\right].
  \label{eq:gauss_fourier}
\end{equation}
For a tracer at the center of its own profile the phase $e^{-i{\bf k}\cdot{\bf x}_0}$ cancels against the tracer phase of the estimator, Eq.~(\ref{eq:final_alm}), and only the real envelope
\begin{equation}
  E(k,x) = e^{-\mathcal A(k)-\mathcal B(k)\,x^2}
  \label{eq:envelope}
\end{equation}
survives, up to a constant that cancels in the ratio of $b_{\ell,m}$. Here
$x=\cos\theta$, $\mathcal A=\tfrac12 k^2\sigma_\perp^2$ and
$\mathcal B=\tfrac12 k^2(\sigma_z^2-\sigma_\perp^2)$. Since $E$ is even in $x$, the dipole vanishes by parity, and since $\mathcal B>0$ for prolate and $\mathcal B<0$ for oblate profiles, $b_{2,0}$ is negative for prolate, zero for spherical and positive for oblate profiles.

\end{appendix}
\end{document}